\documentclass[letterpaper,twocolumn,10pt]{article}
\usepackage{usenix2019_v3}

\usepackage[T1]{fontenc}
\usepackage{graphicx}
\usepackage{amsmath,amssymb}
\usepackage{booktabs}
\usepackage{multirow}
\usepackage{tabularx}
\usepackage[numbers,sort&compress]{natbib}
\usepackage{algorithm}
\usepackage{algpseudocode}
\usepackage{xcolor}
\usepackage{url}
\usepackage{balance}

\graphicspath{{figures/}{./}}

\newif\ifanonymous
\anonymousfalse
\def\anonauthors{Anonymous Submission}

\usepackage{titlesec}
\usepackage{xurl} 
\titlespacing*{\section}{0pt}{1.5ex plus .3ex minus .2ex}{0.7ex}
\titlespacing*{\subsection}{0pt}{1.2ex plus .2ex minus .1ex}{0.5ex}
\titlespacing*{\paragraph}{0pt}{0.9ex plus .2ex}{0.6em}

\begin{document}
\date{}
\title{\Large \bf Plan Before You Deploy: Simulating KV-Cache Management in LLM Serving}

\author{
\ifanonymous
{\rm \anonauthors}\\
Paper \#XXX
\else
\begin{tabular}{ccc}
{\rm Sheng Xiang} & {\rm Zihe Wei} & {\rm Longbin Lai}\\
{\small Tongji University} & {\small Tongji University} & {\small Alibaba Group}\\
{\small\ttfamily xiangsheng@tongji.edu.cn} & {\small\ttfamily weizihe@tongji.edu.cn} & {\small\ttfamily longbin.lailb@alibaba-inc.com}\\[1.1em]
{\rm Dawei Cheng} & {\rm Zhengping Qian} & {\rm Ying Zhang}\\
{\small Tongji University} & {\small Alibaba Group} & {\small Zhejiang Gong Shang University}\\
{\small\ttfamily dcheng@tongji.edu.cn} & {\small\ttfamily zhengping.qzp@alibaba-inc.com} & {\small\ttfamily ying.zhang@zjgsu.edu.cn}
\end{tabular}
\fi
}

\maketitle

\newcommand\blfootnote[1]{%
  \begingroup
  \renewcommand\thefootnote{}%
  \footnote{#1}%
  \addtocounter{footnote}{-1}%
  \endgroup}
\blfootnote{Preprint.}

\begin{abstract}
A large language model (LLM) serving deployment combines a scheduler, parallelism strategy, KV cache policy, and speculation depth, with the optimal configuration dependent on workload, hardware, and the degree of KV-cache spilling out of high-bandwidth memory (HBM). Empirical tuning requires reserving a cluster for weeks, while prior simulation approaches often model the wrong unit of computation: analytical and operator-level models aggregate individual operator latencies despite inference engines fusing them into single CUDA-graph launches, and serving simulators use coarse-grained computation models that ignore cross-tier KV movement. We present TierSim, a KV-cache-aware execution simulator that treats cache state as intrinsic execution state rather than a simple bandwidth term, with each cache block as a first-class object synchronized to captured CUDA-graph execution timelines. TierSim identifies blocks via versioned handles, migrates them across bandwidth-contended memory tiers using fixed primitives, synchronizes compute steps with hyperedge barriers over required blocks, and enforces an address-stability invariant that states when relocating a block invalidates a captured graph and when a virtual-memory-decoupled runtime keeps that graph valid. Prefill and decode step timings are taken from profiled traces of fused launches, so simulated step time equals measured time on every profiled shape; TierSim unifies continuous batching, tensor/expert parallelism, analytical pipeline schedules, prefill–decode disaggregation with KV transfer, multi-tier caching across HBM, DRAM and SSD, and speculative decoding within a single simulation loop. On Ampere and Hopper architecture GPUs, TierSim predicts request latency more accurately than existing simulators; on deployment sweeps it preserves the ranking of configurations as load moves, where simulator-based search and configuration tools produce reversals, and at a fraction of the exhaustive budget it yields the same configuration as exhaustive enumeration. We will release the simulator, experiment scripts, and profiling data upon acceptance.
\end{abstract}
\section{Introduction}

Serving a large language model (LLM) is a systems problem before it is a
modelling problem. An operator who dedicates a cluster to a model and a traffic
mix makes a set of co-dependent choices. An iteration-level scheduler decides
how requests enter each step~\citep{yu2022orca}. The parallel layout decides how
work is split over the tensor, pipeline and expert dimensions. The deployment
topology decides whether prefill and decode share GPUs or run on separate pools
with the key-value (KV) cache handed across the
network~\citep{zhong2024distserve,patel2024splitwise}. A chunk size decides how
a long prompt is taken in~\citep{agrawal2024sarathi}. The memory hierarchy
decides how many KV blocks stay resident in high-bandwidth memory (HBM) and how
much of the remainder spills into DRAM or disk. The speculation depth decides
how much drafting the decoder performs~\citep{leviathan2023fast,chen2023accelerating}.

These choices interact. Mixture-of-Experts (MoE) routing distributes one decode
iteration's work unevenly across the tensor-parallel
group~\citep{jiang2024mixtral,deepseek2024v3}, so the same scheduler behaves
differently on a sparse model than on a dense one. The KV hand-off decides what
a prefill batch does to the decode iterations queued behind it, so chunked
prefill and disaggregation have to be tuned together. Speculation turns a
memory-bound decode step into a compute-heavy verification pass, which moves the
load at which the deployment saturates. The best configuration is also
load-dependent: one that wins at a given offered load rarely wins at another, and
the ranking can reverse across metrics, since the layout with the lowest
per-token latency differs from the one with the highest throughput.

We ask what a candidate deployment will do before anyone commits to it: given a
model, a hardware configuration, a policy set and a load, what request latency
and throughput follow, and how the ranking of candidates changes as load moves.
The question is narrow by design. We stop short of choosing the configuration
for the operator, and of modelling kernels or accelerator design: we estimate
the cost of a deployment so that a sweep of candidates becomes affordable. An
answer is useful only if it arrives in seconds on a laptop and is accurate
enough to order configurations that differ by a wide margin.

In practice the question is answered by measurement: a candidate is deployed on
vLLM or an equivalent engine, the workload is driven through it, and the
percentiles are read. Measurement is the ground truth and the standard we
validate against, yet a single candidate occupies the hardware for the length of
its run, the candidate set is a product of independent dimensions, and a
measured conclusion expires as soon as the engine or the device changes.

Serving decisions are increasingly made by a search loop rather than by a
person. A released configuration tool sweeps a space that exceeds ten thousand
permutations~\citep{xu2026aiconfigurator}, and code-level search reports the
same constraint from the inside: the wall-clock of one evaluation bounds how
many generations a search reaches, whatever a candidate costs to
propose~\citep{novikov2025alphaevolve}. The direction of travel is a loop
that improves the serving stack it runs on---a self-improvement loop in the
small---whose evaluation budget is set by the search rather than by the cluster,
and which therefore needs an evaluator that is cheap, deterministic, and open to
any group that can run the tables.

Two families of simulators offer an alternative. \emph{Analytical and
operator-level graph simulators} time a forward pass by summing per-operator
terms---from a Roofline model~\citep{williams2009roofline}, from isolated
operator measurements, or from a learned per-kernel efficiency
factor~\citep{yao2026kernelsightlm}. \emph{Serving-level
simulators}~\citep{agrawal2024vidur,cho2024llmservingsim,feng2026frontier}
model the scheduler and the request flow and compute at layer or block
granularity. A third line searches accelerator and hardware design
space~\citep{zhang2024llmcompass} rather than deployment decisions on clusters
that already exist.

\begin{figure*}[t]
\centering
\includegraphics[width=\textwidth]{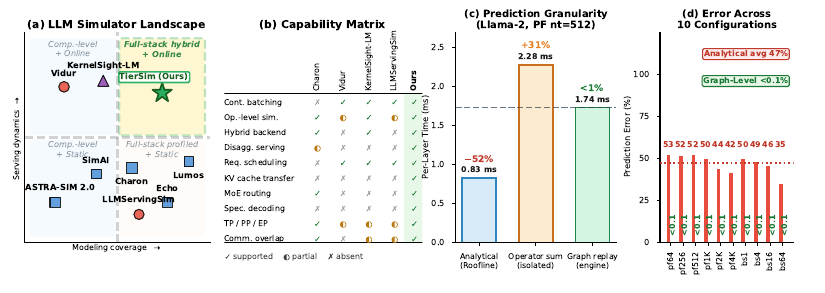}
\caption{Why TierSim's design point is both unoccupied and
accurate. (a)~Simulator landscape: squares are training simulators, circles
inference simulators, the triangle a cross-generation predictor. TierSim sits in
the full-stack online-serving quadrant. (b)~Capability comparison, detailed in
Table~\ref{tab:simulator-comparison}. (c)~Llama-2-13B prefill
(nt{=}512, A800): the Roofline falls 52\% below the replayed layer, operator sums
sit 31\% above it. (d)~Over 10 configurations, analytical prediction errs by 47\%
on average and fused kernel lookup by $<$0.1\%.}
\label{fig:motivation}
\end{figure*}

However, each family has limits where the other is precise, and that gap falls
inside the scope of deployment decisions. Summing per-operator terms
estimates work that the engine fuses away: a production engine captures a step
into a single graph and replays it, so the launch overheads and the vendor-tuned
kernels that dominate a small batch stay out of the sum, while isolated
measurements double-count the sub-operations that fusion has removed. Profiling
whole graphs removes that error but captures the graph once: the iterative
decode loop, the scheduler's decisions between iterations and a growing queue
all sit outside a static capture. Serving-level simulators get the scheduling
right and the computation wrong, because layer-granular timing misses expert
routing, speculative verification and the custom attention kernels, and because
their timing is bound to the device they were profiled on. Both families leave
the movement of KV between memory tiers off the same time line as the step that
waits for it, so the cost of a spill stays unattributed. Holding scheduling,
disaggregation, routing, the KV lifecycle and speculation in one model is what
the released simulators leave open (Figure~\ref{fig:motivation}(a,b)).

What organizes the design is a single observation about the execution unit: the
indivisible unit of work in a production engine is the CUDA-graph launch, one
level above the operator and the layer. An engine captures a fused sequence of
kernels once per decode step and replays it, so the unit the GPU sees already
contains the fusion, the launch overhead and the vendor-tuned kernels. A
simulator that sums anything finer estimates work the engine has eliminated, and
a post-hoc fusion correction tries to undo an error that profiling at the right
granularity avoids. If we profile the fused launches as executed---CUDA events
around each kernel, reached through forward hooks and keyed by model, phase and
shape---then the simulated graph-level time is the measured time on every
profiled shape, and the only open question is what happens outside the profiled
table.

We build TierSim on that observation. The hardware-specific part of prediction
collapses into one profiling pass per (model, platform) pair, and everything
dynamic---queues, batch composition, parallelism, KV movement across HBM, DRAM
and SSD tiers, speculation---rests on the resulting table. Five components share
it: a workload generator, a scheduling engine, a graph-level computation
simulator, a communication simulator and a KV lifecycle layer that attributes to a step the
tier traffic it waits on. They advance in a two-phase loop, so
batch composition and per-iteration latency feed back on each other, and the
queueing effects beyond a static graph's reach emerge from the schedule. Because
hardware enters only through the table, a new deployment question is answered by
editing a configuration, and a new accelerator costs one profiling pass rather
than a rewrite. The design contributes:
\begin{itemize}
\item \emph{Launch-granular simulation}: each forward pass is timed from measured
whole-graph replays rather than from sums over individual operators.
\item \emph{A KV lifecycle as primitives and hyperedges}: allocations, migrations
and frees across HBM, DRAM and SSD tiers share the time line with the replay,
and the address that names a block stays stable while a replay runs (hyperedges
gate a step on several cache operations at once).
\item \emph{A search over that space}: two of its sub-problems are NP-hard, a
planner with a stated bound solves each, and coordinate descent reaches the
exhaustive optimum while evaluating five percent of the configurations.

\item \emph{One model for the interacting dimensions}: continuous batching,
tensor and expert parallelism, analytically modelled pipeline schedules,
prefill--decode disaggregation with KV transfer, and speculative decoding.
\item \emph{An evaluation against the engine on two platforms}: case studies
that end in a deployment decision, and an artifact that will be made available
upon acceptance.
\end{itemize}

We validate against vLLM on two platforms---an A800 node with a sparse MoE
model and an H100 with a dense model---at request and step granularity, and we
re-run four published simulators on the same hardware against the same
measurements rather than quoting their papers. Nine dimensions are exercised end
to end, from scheduling policy to speculative depth, and one of them is measured
rather than simulated: a three-tier KV stack on a rotational disk, to see what
the lifecycle layer should be estimating. Headline agreement on the A800
deployment is within 0.6\%/0.2\% (TTFT/TBT); the rest of the error budget and
every case study appear with their protocol in Section~\ref{sec:evaluation}.

TierSim therefore answers, in seconds and on a laptop, what a serving deployment
will do at a load outside the measured set, including the tail of the latency
distribution, the effect of a scheduler change, and the overhead of a cache that
outgrows its tier. It does so with a clear account of what it knows: what the
table covers is exact, and what lies outside the table is returned as an error
rather than hidden inside a correction factor.

\section{Background and Core Challenges}
\label{sec:background}

\subsection{Background: Execution Stack of Production Inference Engines}

A transformer block alternates attention over the token history with a position-wise feed-forward network~\citep{vaswani2017attention}; a serving engine runs one forward pass per iteration and samples one token per request from the resulting distribution.

Production engines such as vLLM~\citep{kwon2023efficient} and SGLang~\citep{zheng2024sglang} execute a standard iteration loop: the scheduler selects requests for the next iteration, the runtime assembles inputs (token ids, positions, per-request KV block tables), the model runs one forward pass, the sampler emits one token per request, and finished requests release their cache blocks. PagedAttention allocates KV cache in fixed-size blocks, allowing a batch to address non-contiguous blocks via an indirection table. Decode re-reads all weights and the full cache every step: for example, Llama-2-70B in FP16 occupies 140,GB, corresponding to $\sim$70,ms of pure streaming at the 2,TB/s HBM bandwidth of an A100, making decode bandwidth-bound while prefill, dominated by large matrix products, is compute-bound. Iteration-level scheduling as in Orca~\citep{yu2022orca} replaces static batches: requests join and retire at iteration boundaries, so batch composition changes at every step.

To eliminate per-kernel dispatch overhead and gaps between dependent kernels, production engines capture the kernel launch sequence of a forward pass into a CUDA graph and replay it with a single host call. Capture requires fixed shapes, fixed device addresses and pre-staged metadata, so engines capture one graph per batch-size bucket, pad batches to the nearest captured size, and re-capture when shapes fall outside the captured set. The indivisible unit of hardware execution is the replayed graph, not the individual operator.

\subsection{Well-Established System Properties and Optimizations}

Modern LLM serving systems support a standard set of parallelism strategies and deployment topologies. Tensor parallelism~\citep{narayanan2021efficient} shards every weight matrix across devices and introduces an all-reduce operation per layer; pipeline parallelism splits the model into sequential stages, with the critical path determined by the slowest stage; expert parallelism routes each token to a subset of experts in MoE architectures and adds all-to-all dispatch and combine steps~\citep{jiang2024mixtral,deepseek2024v3}, making step time a function of the maximum load across experts under skewed routing. Deployments may be co-located (prefill and decode sharing GPUs) or disaggregated (separate pools with KV cache transferred over the network)~\citep{zhong2024distserve,patel2024splitwise}, and long prompts are commonly processed via chunked prefill to bound per-iteration token budgets~\citep{agrawal2024sarathi}. All of these configurations are well-documented in production and form the standard design space for serving deployments.

Multi-tier KV cache hierarchies are a standard approach to scaling context length and request concurrency. KV caches allocated via PagedAttention spill from high-bandwidth memory (HBM) to DRAM and eventually rotational or flash SSD as the working set grows. The latency gap across memory tiers is orders of magnitude, and cache migration is typically managed by offload engines or host-side prefetch policies.

Speculative decoding~\citep{leviathan2023fast,chen2023accelerating,liu2024online} is a widely adopted latency optimization that uses a smaller draft model to propose K candidate tokens, which the target model verifies in a single forward pass. Net speedup depends on the token acceptance rate \(\alpha\) and the relative cost of verification versus independent decode steps, and acceptance rates vary dynamically with prompt content and target model properties.

\subsection{Existing Simulation Paradigms and Their Limitations}

Two dominant families of LLM serving simulators have been proposed, both built on the principle of modular decomposition.

First, \emph{analytical and operator-level simulators} estimate latency by summing per-operator terms, derived either from Roofline bounds~\citep{williams2009roofline}, isolated operator measurements, or learned per-kernel efficiency factors~\citep{yao2026kernelsightlm}. Second, \emph{serving-level simulators}~\citep{agrawal2024vidur,cho2024llmservingsim,feng2026frontier} model request scheduling and traffic flow, and compute latency at layer or block granularity. A separate line of work explores accelerator and hardware design spaces~\citep{zhang2024llmcompass} rather than deployment decisions on existing clusters.

Both families exhibit systematic accuracy gaps. Analytical models underestimate launch overhead and fused kernel optimizations, while isolated operator measurements double-count sub-operations removed by graph fusion. Serving-level simulators capture scheduling dynamics but fail to model fine-grained effects such as MoE routing skew, speculative verification overhead, and custom attention kernels. Critically, neither family integrates KV cache movement across memory tiers into the same timeline as compute steps, so the latency impact of cache spillover is largely unaccounted for. The root cause of these gaps, however, is not a lack of calibration, but a fundamental mismatch between modeling assumptions and real system behavior, which we formalize in the next section.

\subsection{Fundamental Challenges: The Breakdown of the Additive Modularity Assumption}

All existing simulation paradigms rest implicitly on the \emph{additive modularity assumption}: that a system can be decomposed into independent functional modules, and that total latency equals the linear sum of individual module latencies. This assumption has underpinned decades of system performance modeling, but it breaks down fundamentally in modern LLM serving systems, giving rise to three core challenges that impose a structural ceiling on simulation accuracy.

\subsubsection{Challenge I: Indivisible Fused Execution and Granularity Misalignment}

Production inference engines fuse multiple logical operators into a single CUDA graph launch, eliminating inter-kernel dispatch gaps, merging redundant memory accesses, and integrating vendor-optimized custom kernels. As a result, the physical boundaries between logical operators disappear entirely within a captured graph.

Existing simulation methods all operate at granularities finer than or coarser than the actual execution unit. Analytical and operator-level models sum per-operator latencies, which double-counts sub-operations that fusion has removed and omits launch overhead and fused-kernel performance gains. Serving-level models operate at layer granularity, which misses the shape-dependent efficiency gains of fusion. The error is not a fixed offset: across 71 profiled A800 samples, the analytical Roofline model errs by 89.4

The fundamental problem is granularity misalignment: as long as the simulation unit differs from the engine's actual indivisible execution unit (the fused CUDA graph launch), decomposition-induced error is unavoidable. Accurate simulation therefore requires the modeling granularity to exactly match the native execution granularity of the engine.

\subsubsection{Challenge II: Temporal Coupling Between Compute and KV Lifecycle}

When KV cache spills beyond HBM, the resulting latency is not simply an additive term on top of compute time. Cache migration operations share the same scheduling timeline as compute iterations: a pending KV transfer blocks the start of a decode step, and the resulting queue delay propagates across all subsequent iterations, creating a cascading effect on tail latency. The magnitude of the impact depends dynamically on batch composition, queue depth, and migration timing, rather than being a fixed per-byte cost.

Existing simulators treat KV transfer as an independent overhead, either omitting it entirely or adding it as a linear term to compute latency. This implicitly assumes compute and data movement are independent modules, which violates the temporal coupling of the real system. Linear superposition systematically underestimates tail latency, especially under high load, because it cannot capture queueing cascades.

Accurate modeling of tiered KV cache therefore requires that cache allocation, migration, and release events be placed on the same timeline as compute steps, and that their impact on scheduling be modeled explicitly rather than added as a post-hoc correction.

\subsubsection{Challenge III: Non-Linear Interactions Across Deployment Dimensions}

Deployment decisions across scheduling policy, parallelism strategy, KV cache configuration, and speculative decoding depth are not independent. MoE routing skew amplifies scheduling queueing effects; KV cache spillover erodes the benefits of speculative decoding; disaggregated deployment changes batch composition, which in turn alters fusion efficiency. Tuning one dimension in isolation often leads to suboptimal outcomes in others, and the ranking of configurations can reverse across load levels.

Existing simulators typically model a subset of these dimensions, or apply separate correction factors for each one. This implicitly assumes that total performance is the linear combination of individual dimension effects, which ignores the non-linear interactions mediated by the shared execution pipeline and scheduling queue.

Capturing these interactions requires that all deployment dimensions be modeled within a single unified scheduling loop, so that cross-dimensional effects emerge naturally rather than being patched in via correction terms.

Across all three challenges, the core issue is the same: the additive modularity assumption that underpins traditional performance modeling no longer holds. Patchwork improvements to existing paradigms — better operator calibration, additive KV delay terms, fixed load-imbalance factors — cannot overcome this structural limitation. A fundamentally new simulation paradigm is required, built around the native execution properties of production inference engines.

\subsection{Design Implications for a New Simulation Paradigm}

The three core challenges directly imply three core design principles for a new simulator, which form the foundation of TierSim:

\begin{enumerate}
\item \emph{Model at the native execution granularity.} Use the fused CUDA graph launch — the actual indivisible unit of work in production engines — as the minimum simulation unit, eliminating decomposition-induced error at the source.
\item \emph{Couple compute and KV lifecycle on a unified timeline.} Treat KV cache operations as first-class scheduling events on the same time axis as compute steps, to accurately capture queueing cascades and tiered memory overhead.
\item \emph{Model all dimensions within a single scheduling loop.} Integrate scheduling, parallelism, disaggregation, KV tiering, and speculative decoding in one unified execution loop, so that cross-dimensional non-linear interactions emerge naturally.
\end{enumerate}

These principles directly address the structural limitations of existing paradigms, and they map point-for-point to the system design presented in Section~\ref{sec:design}.
\section{System Design}
\label{sec:design}

This unified design enables the nine dimensions of Section~\ref{sec:evaluation}, covering scheduling, MoE routing,
speculative decoding, disaggregated serving, chunked prefill and KV cache
transfer. The block holds these dimensions together, because every dimension
changes when a block is read, where it lives, or which step waits for it. We
therefore model the block's residency and movement as a first-class object and
build the rest of the design on top of it.

\subsection{Architecture Overview}

\begin{figure}[t]
\centering
\includegraphics[width=\columnwidth]{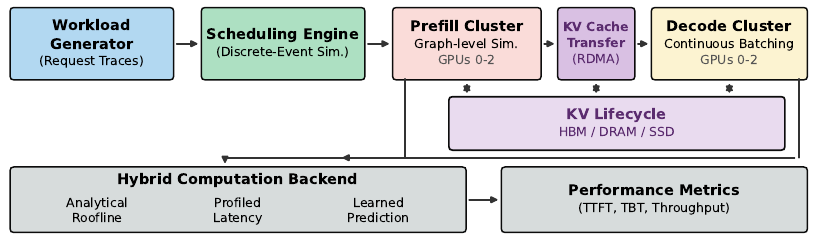}
\caption{TierSim architecture. The scheduler dispatches prefill and decode requests to separate clusters; prefill caches reach decode nodes by RDMA transfer, and per-kernel times come from one of three backends.}
\label{fig:architecture}
\end{figure}

Figure~\ref{fig:architecture} illustrates the architecture: a
\emph{workload generator}, a \emph{scheduling engine} performing
iteration-level admission and routing, a \emph{graph-level computation
simulator} timing each forward pass at fused-CUDA-kernel granularity,
a \emph{communication simulator} modelling tensor-, pipeline- and
expert-parallel traffic, and a \emph{KV lifecycle layer} that tracks each
block's tier, handle and epoch. The five components interact in a two-phase loop. Phase~1 admits requests and computes prefill latency before the KV cache is transferred;
Phase~2 forms decode batches from the requests whose caches have arrived
and simulates one graph-level forward pass per iteration.
The clock advances after each batch, so the batch the engine forms determines
the latency incurred by the next iteration.

\subsection{Continuous Batching Simulation}

\label{sec:continuous-batching}

Each iteration runs the same five steps: admit the ready requests, compose the
batch, simulate one forward pass, retire the finished requests, and advance the
clock. The latency of that pass is read from the table for the batch that was
formed.

\subsection{Disaggregated Serving Model}

\label{sec:pd-disagg}

A prefill node traces the prefill forward pass of each admitted batch and
produces its KV cache. A long input can be split into chunks of
configurable size~\citep{agrawal2024sarathi} and processed sequentially, each
chunk attending over its own tokens plus the accumulated KV cache of its
predecessors. Chunking reduces attention cost from $O(n^2)$ to $O(c \cdot n)$
for chunk size $c$. The KV cache then has to reach a decode node;
TierSim models three strategies---DIRECT, PIPELINED and
STORE\_FORWARD---under the transfer-time model
\begin{equation}
    T_{\text{kv-transfer}} = \frac{S_{\text{kv}}}{B_{\text{link}}} + L_{\text{link}}
\end{equation}
with $S_{\text{kv}}$ the KV cache size, $B_{\text{link}}$ the interconnect
bandwidth and $L_{\text{link}}$ the link latency; the transport-protocol model (RoCEv2, InfiniBand, TCP/IP) is in the artifact. Decode nodes generate tokens autoregressively
(Section~\ref{sec:continuous-batching}), and nine scheduling
policies---FCFS, SJF, LJF, SRTF, Random, MLFQ, PO, OPT and
LightLLM---select the batches, with requests routed by static round-robin
assignment.

\subsection{Graph-Level Computation Simulation}

\label{sec:operator-sim}

For each forward pass the simulator traces the operator graph and computes
per-operator time with the hybrid backend introduced
by Charon~\citep{yang2026charon}: an \emph{analytical engine} applying the
Roofline model~\citep{williams2009roofline} with calibrated efficiencies
\begin{equation}
    T_{\text{op}} = \max\left(\frac{\text{FLOPs}}{\eta_c \cdot \text{Peak FLOPS}}, \frac{\text{Bytes}}{\eta_m \cdot \text{Memory BW}}\right)
\end{equation}
($\eta_c{=}0.85$, $\eta_m{=}0.90$ on A800); a \emph{profiled engine}
fitting piecewise linear regressions to measured latencies and caching
them for $O(1)$ lookup; and a \emph{learned engine} predicting unseen
shapes with a random forest.

\textbf{Kernel fusion granularity.} The simulator's minimum execution unit
equals the production system's indivisible one---the CUDA graph kernel
launch. Serving frameworks fuse several logical operators into one launch,
so profiling these fused sub-modules with CUDA-event-instrumented forward
hooks captures the fusion for free: the simulated graph-level time
\emph{is} the measured fused kernel time. \textbf{MoE routing and
speculative decoding.} Each token is routed to its top-$k$ experts, with
per-expert time derived from the expert's MLP parameters and token count
and load imbalance reported as $\max_g(T_g)/\mathrm{mean}(T_g)$; the draft
model proposes $K$ tokens and the target verifies them in one forward
pass, with acceptance rate $\alpha$ fixing how many survive.

\subsection{KV Lifecycle as a First-Class Object}
\label{sec:kv-lifecycle}

\textbf{Handles and primitives.} When a request's cache outgrows HBM, the block
moves through more than a copy: different components of the engine allocate,
read, write, migrate and release it. Those components are the block allocator,
the attention kernel, the offload manager and the prefetch policy. The life of
a block therefore spans several layers, and a simulator that times only the
forward pass sees the bytes while the events that gate them stay invisible. We name the block by a handle
$h=(\mathit{block\_id},\mathit{epoch})$, with residency the state
$\sigma(h)\in\{\textsc{Free},\textsc{Hbm},\textsc{Dram},\textsc{Ssd}\}$, and
put every event that touches it on the same time line as the replay.
Each event is one of six primitives,
$p=(\mathit{op},h,\mathit{bytes},\mathit{src},\mathit{dst},t_{\text{ready}})$
with
$\mathit{op}\in\{\textsc{Alloc},\textsc{Read},\textsc{Write},\textsc{Migrate},\textsc{Release},\textsc{RefCnt}\}$.
A \textsc{Read} or \textsc{Write} incurs $\mathit{bytes}/\mathrm{BW}[\sigma(h)]$
against the tier that holds the block; a \textsc{Migrate} incurs the cost at
both endpoints, or only at the slower one when the transfer overlaps;
\textsc{Alloc},
\textsc{Release} and \textsc{RefCnt} are metadata events. Each primitive
carries a ready time and moves the clock by its own cost, so the delay a
migration imposes is incurred by the step that waits for it.

\textbf{Hyperedges.} A dependency between kernels is an ordinary edge; a
replay that consumes lifecycle events waits instead on a \emph{set} of
primitives issued by different components, possibly on the host and possibly
well before the replay. We write it as a hyperedge $e=(P_e,g_e)$, with $P_e$
that set and $g_e$ the graph node, and call $e$ enabled iff every prerequisite
has finished, i.e.,
$t_{\text{start}}(g_e)=\max(t_{\text{free}},\,\max_{p\in P_e}t_{\text{done}}(p))$.
The replay duration is read from the graph table, $T(g_e)$, rather than
estimated here, which keeps the two halves of the model independent. One primitive can
be a prerequisite of several hyperedges---a single migration unblocks every
step that reads the block---so the enable condition is stated per primitive,
and the scheduler needs a block's reference count to compose the next batch.

\textbf{The address-stability invariant.} For every handle $h$ that $g_e$
touches, $\mathit{epoch}(h)$ is constant over the interval
$[t_{\text{start}}(g_e),\,t_{\text{start}}(g_e)+T(g_e)]$. Two real causes
break this invariant. A \textsc{Migrate} can change the physical page underneath a graph
captured against the old address, and a re-capture can retire the graph while
a replay of its predecessor is still in flight; either way the addresses
embedded in the kernel arguments cease to reference the data the kernel reads. The replay then falls
back to the eager path, $T_{\text{eager}}=f\cdot T(g_e)$, with $f$ the engine's
fallback factor.
vAttention removes the first cause at the system level by decoupling a block's
virtual address from its physical pages, so a migration stays invisible to the
kernel that reads it~\citep{prabhu2024vattention}; Foundry shows that the
second is a property of capture, since a captured context binds the addresses
embedded in its kernels and a changed address invalidates replay, beyond
the mapping~\citep{liu2026foundry}. The invariant is what lets replay and
lifecycle coexist in one model: it states exactly when the table value applies and when the eager value must
be used.

\subsection{Keying and Coverage of a Table}
\label{sec:keying}

The table is keyed by \emph{(phase, batch size, KV length) rather than by
operator}. Batch size is the padded capture size the engine will actually
replay, rather than the number of requests: an engine with a batch of three
replays its four-slot graph, so padding is inherent to execution and must
therefore be included in the lookup key. KV length is bucketed coarsely,
because attention time grows smoothly within a bucket, while the weight traffic
that dominates small batches stays constant. Phase is explicit: prefill and
decode graphs are captured separately and have different kernel sets.

Two consequences follow. First, ragged batches are the normal case rather than
an error. A decode step with 40 requests is described by its batch size and an
aggregate KV length, even when the contexts of those requests differ by
hundreds of tokens, and the resulting error stays inside the replay variation
reported in Section~\ref{sec:evaluation}. Second, coverage is a design
parameter: a table that covers the capture sizes an engine uses can be exact
for those sizes, whereas a table over arbitrary powers of two leaves gaps that
the fallback predictor fills.

Inside the graph table, every lookup returns a measured point. On a key miss,
the simulator falls back to the fused kernel predictor, which interpolates over
measured kernels. It also tracks which calculation path was used, so readers
can distinguish exact table lookups from interpolated estimates.

\subsection{Communication Modeling}

\label{sec:communication}

\textbf{Tensor parallelism:} all-reduce and all-gather within a
tensor-parallel group~\citep{narayanan2021efficient} follow the
bandwidth-latency model
\begin{equation}
    T_{\text{allreduce}} = \alpha \cdot \frac{2(N-1)}{N} \cdot M + \beta \cdot (N-1)
\end{equation}
with message size $M$, group size $N$ and $\alpha,\beta$ set by the
interconnect. \textbf{Expert parallelism (EP)} models all-to-all dispatch and
combine. \textbf{Pipeline parallelism} is modelled analytically rather than
from the profile table: the fill and drain time of a schedule follows from the
micro-batch count and the imbalance between stages, and activation transfer
between stages is a point-to-point message. Pipeline estimates therefore carry
first-order accuracy, since they rest on the schedule model alone; the
evaluation exercises TP and EP against measurements and reports pipeline
parallelism through this analytical path. Concurrent communication and
computation are each slowed on A800 with NVLink ($\sim$15\% and $\sim$20\%) and
the iteration time is $\max(\text{adjusted compute}, \text{adjusted comm})$ per
layer, which captures overlap to first order.

\subsection{Searching the Deployment Configuration Space}
\label{sec:design-search}

Choosing a deployment is a discrete optimization over the dimensions modelled
above. Two of its sub-problems are NP-hard: placing each request's KV working
set into tiers under capacity, and packing prefill work into iterations under a
token budget. We state the reductions in the supplementary appendix.

We therefore run two planners under coordinate descent. The tier planner solves
the two-tier instance as a knapsack under a fully polynomial-time approximation
scheme that bounds the bytes read saved; the cost bound picks up a factor of the
bandwidth ratio. The packing planner is first-fit-decreasing, with its known
11/9 ratio, and the chunked variant drops that guarantee.

The search is one-dimensional coordinate descent with early stopping: three
rounds, seeded at the middle of each dimension's range. Across the 576-point
space of six dimensions (scheduler $4 \times$ KV transfer $2 \times$ chunk
$4 \times$ speculation $3 \times$ decode batch $3 \times$ decode nodes $2$), at
three offered loads, it evaluates 27, 28 and 27 points---about five percent of
the space---in 17.1, 26.5 and 46.7 seconds on four cores, against 477, 692 and
1222 seconds for enumeration. It matches enumeration's
objective value at every load, returning the exhaustive optimum on the
enumerated grid. The search is what makes the sweep affordable, and
Section~\ref{sec:evaluation} reports the gap against exhaustive enumeration.
\section{Implementation}
\label{sec:implementation}

\subsection{Software architecture}

TierSim is $\sim$8{,}500 lines of Python in ten sub-packages:
\texttt{execution/} (time predictors and speculative decoding),
\texttt{scheduling/} (continuous batching and chunked prefill),
\texttt{parallelism/} (tensor, pipeline and expert parallelism),
\texttt{topology/} (NVLink, RoCEv2 and TCP transfer models),
\texttt{cluster/} (nodes and resource management), and five support packages:
\texttt{analysis/}, \texttt{design/}, \texttt{trace/}, \texttt{entities/} and
\texttt{kv\_lifecycle/}. Parts of the implementation and of the experimental
harness were written with the assistance of coding agents; the design, the
measurements and every reported number were produced and checked by the
authors.
Three simulation engines share the execution predictors: a co-located
engine, a disaggregated engine that models prefill and decode nodes
separately, and an event-driven engine for arbitrary tensor- and pipeline-parallel (TP+PP)
deployments.
All three consume the same predictor interface, so a profiling table can be
swapped without touching the simulator core. Architecture parsing reuses
Hugging Face Transformers~\citep{wolf2020transformers}, which keeps model
dimensions in sync with the checkpoint that was profiled.

\paragraph{KV lifecycle layer.} The model of Section~\ref{sec:kv-lifecycle}
is a separate sub-package, \texttt{kv\_lifecycle/}, and is off by default:
\texttt{kv\_lifecycle\_mode} toggles every overhead the layer introduces, so a
run that leaves the mode off produces the same results as a build without the
layer. With the mode on, a step's primitive traffic is accounted for through a
hook beside the execution predictor; hyperedges act as barriers counted down by
their prerequisites; and a replay falls back from the table value when a
referenced block changes epoch inside its execution window, applying the eager
factor instead. The same hook accepts
\texttt{ablate=\{migrate,hyperedge,refcnt\}}, which drops migration transfer
cost, the barrier or reference-count enforcement, so each measurement can be
attributed to the component responsible for it.

\subsection{Profiling pipeline}

The graph-level table is produced by capturing the engine's own CUDA
graphs rather than by timing operators in isolation. For each target batch
size the pipeline (i)~runs a clean prefill, (ii)~replays the captured
decode graph under \texttt{torch.profiler}, (iii)~cuts the kernel timeline
into per-layer segments, and (iv)~records the median of several replays
together with the observed spread. Two independent segmentation
strategies---kernel-trace periodicity and in-graph marker kernels---are
used to cross-check each layer, and a truncated-prefix variant validates
the whole-graph total. Each table is distributed alongside a metadata file that records the device
clocks, prompt construction, capture sizes and KV-length protocol, so a table
can be regenerated or audited without reading the profiling code. A row is re-measured rather than averaged when the two
segmentation cuts differ by more than the replay noise.
Because we profile the engine's native execution graph, the pipeline works
without model surgery and without a per-operator harness: a new model shape is profiled by
starting the engine on that model and running the same script. The overhead is
dominated by engine start-up and the number of capture sizes, rather than the
number of operators in the model.

Section~\ref{sec:evaluation} evaluates the resulting accuracy.

\subsection{Prediction hierarchy and fallback}

A predictor is selected per experiment. The graph-level predictor returns
the measured replay time for a profiled \emph{(phase, batch, KV length)}
point.
When a configuration falls outside the profile, the simulator falls back to a
fused kernel table, then to an operator table with a fitted efficiency
model, and finally to a Roofline model; the fallback used for each result
is recorded in the output JSON. Tables are located by a resolver that
accepts either a full path or a bare file name, which keeps historical
dataset layouts working after the profiling data was reorganised by
hardware and model.

\subsection{Runtime overhead}

Simulation is CPU-only: once the tables exist, it runs on a machine without a
GPU. A
30-second serving scenario (QPS~10, TP~4, 512-token prompts, 128 decode
tokens) simulates in 0.8\,s on four cores; a 48-configuration
design-space sweep completes in 53\,s, and the full nine-dimension
sweep takes 334\,s. The overhead is
dominated by the discrete-event loop rather than by table lookup.

\subsection{Validation against a real engine}

For validation we run the same workload on a vLLM server and inside the
simulator, using request-level ground truth (TTFT and TBT percentiles).
The profiling tables are harvested from the same engine build, which keeps
kernel selection consistent between measurement and prediction; when the
engine version differs, the table is regenerated rather than rescaled.

\subsection{Testing}

The repository contains 367 unit tests covering predictors, schedulers,
parallelism models and the transfer models; the suite runs in about 30\,s
on a laptop. Integration tests replay a recorded request trace and compare
the simulator's output against stored reference metrics.
\section{Evaluation}
\label{sec:evaluation}

We evaluate TierSim on live A800 and H100 clusters to answer five questions.

\begin{itemize}
\item \textbf{RQ1 (Accuracy against the engine).} On requests the engine
actually serves, and on shapes the profiler never saw, does a simulated step
take the time a measured step takes, and how do existing simulators compare on
the same runs?
\item \textbf{RQ2 (What accuracy costs).} What does each of the three backends
cost in error---analytical Roofline, profiled piecewise-linear, and the
lookup-based high-fidelity predictor---and where does the correction factor
stand in for a profiled launch?
\item \textbf{RQ3 (Which mechanisms carry the accuracy).} Under one code path
and one set of profiles, how much does each lifecycle mechanism contribute:
captured graph timing, contended tier queues, hyperedge barriers,
address-epoch fallback, and closed-loop scheduling?
\item \textbf{RQ4 (Deployment decisions).} Does simulating at this granularity
change which deployment an operator should choose---over scheduling policy,
MoE routing, speculation depth, chunked prefill, KV transfer strategy,
disaggregation, and tiered cache capacity?
\item \textbf{RQ5 (Cost of an answer).} What must be profiled before a
deployment can be simulated, and how long does a sweep take on a CPU?
\end{itemize}

The subsections that follow take these questions in order, and each reports the
per-configuration detail behind its figures in the artifact. All experiments
use the Qwen3-30B-A3B MoE model (48 layers, 128 experts, top-8 routing) unless
stated otherwise.

\subsection{Experimental Setup}
\label{sec:exp-setup}

Experiments run on A800 80\,GB GPUs (TP{=}4 intra-node, or TP{=}1 for the
single-GPU continuous-batching validation) with the primary model
Qwen3-30B-A3B~\citep{qwen2025qwen3}, and on an H100 with
Llama-2-13B~\citep{touvron2023llama2} for cross-model validation.
Requests arrive by a Poisson process at QPS $\in \{2,5,10,20,30\}$ with
prefill lengths $\in \{256,512,1024\}$ and decode length 128. Serving-level
ground truth is measured with vLLM v0.18.0 (co-located TP{=}4, five
configurations; eager TP{=}1, three) and graph-level ground truth with CUDA
events over fused kernel launches. The tables below compare medians; the artifact reports the p99 series.

\subsection{Comparison with Existing Simulators}
\label{sec:simulator-baseline}

We rerun the vLLM ground-truth configurations of
Section~\ref{sec:exp-setup} (values in Table~\ref{tab:moe-e2e-validation})
with Vidur~\citep{agrawal2024vidur}, Frontier~\citep{feng2026frontier} and
the graph-level predictors Charon~\citep{yang2026charon} and
KernelSight-LM~\citep{yao2026kernelsightlm}, installed on the same A800
hardware and profiled at operator granularity.\footnote{The code of
KernelSight-LM~\citep{yao2026kernelsightlm} remained unavailable as of September 2026; we
re-implement its roofline$\times$efficiency method from the paper.}

\textbf{Serving-level comparison.}
Table~\ref{tab:serving-baseline} compares TierSim, Vidur and Frontier against
the same vLLM measurements. The simulator is within 1.2\% on both metrics
(Table~\ref{tab:moe-e2e-validation}); both baselines fail to predict request
latency, and their errors are complementary: Frontier predicts decode closely
but over-predicts prefill by one to two orders of magnitude, while Vidur
underestimates both phases, consistent with modelling this MoE stack as dense
and omitting the routed expert computation. Both are driven with exactly the
same request counts, arrival process and hardware as the vLLM ground truth.

\begin{table}[t]
\centering
\caption{Serving-level comparison vs.\ vLLM (A800, Qwen3-30B-A3B, TP{=}4,
co-located). Mean absolute percentage error (MAPE) against vLLM P50; lower is
better.}
\label{tab:serving-baseline}
\footnotesize
\setlength{\tabcolsep}{3pt}
\begin{tabular}{@{}lrrr@{}}
\toprule
\multicolumn{4}{@{}l}{\textbf{TTFT MAPE (\%)}} \\
\textbf{Config} & \textbf{TierSim} & \textbf{Vidur}$\ddagger$ & \textbf{Frontier}$\dagger$ \\
\midrule
pf{=}512, qps{=}2  & 0.4 & 70.8 & 221.1 \\
pf{=}512, qps{=}5  & 1.2 & 68.9 & 242.7 \\
pf{=}512, qps{=}10 & 0.7 & 67.0 & 243.6 \\
pf{=}256, qps{=}5  & 0.1 & 77.9 & 67.3 \\
pf{=}1024, qps{=}5 & 0.4 & 51.2 & 578.1 \\
\midrule
\textbf{Average} & \textbf{0.6} & \textbf{67.2} & \textbf{270.6} \\
\bottomrule
\end{tabular}

\vspace{4pt}
\begin{tabular}{@{}lrrr@{}}
\toprule
\multicolumn{4}{@{}l}{\textbf{TBT MAPE (\%)}} \\
\textbf{Config} & \textbf{TierSim} & \textbf{Vidur}$\ddagger$ & \textbf{Frontier}$\dagger$ \\
\midrule
pf{=}512, qps{=}2  & 0.1 & 72.3 & 1.0 \\
pf{=}512, qps{=}5  & 0.6 & 66.5 & 3.0 \\
pf{=}512, qps{=}10 & 0.1 & 61.7 & 3.2 \\
pf{=}256, qps{=}5  & 0.1 & 69.1 & 0.7 \\
pf{=}1024, qps{=}5 & 0.1 & 62.7 & 4.2 \\
\midrule
\textbf{Average} & \textbf{0.2} & \textbf{66.5} & \textbf{2.4} \\
\bottomrule
\end{tabular}
\end{table}

\begin{table}[t]
\centering
\caption{Per-layer MAPE (\%) by model and phase; aggregates below.}
\label{tab:graph-baseline}
\footnotesize
\setlength{\tabcolsep}{3pt}
\begin{tabular}{@{}llrrr@{}}
\toprule
& & \multicolumn{3}{c}{\textbf{Per-layer MAPE$\downarrow$}} \\
\cmidrule(lr){3-5}
\textbf{Model} & \textbf{Phase} & \textbf{Ours} & \textbf{Charon} & \textbf{KernelSight} \\
\midrule
\multirow{2}{*}{\shortstack{Qwen3-\\30B-A3B}} & Prefill & \textbf{$<$0.1\%} & 80.6\% & 81.1\% \\
& Decode & \textbf{$<$0.1\%} & 54.2\% & 7.5\% \\
\cmidrule(lr){2-5}
\multirow{2}{*}{\shortstack{Llama-2-\\13B}} & Prefill & \textbf{$<$0.1\%} & 37.5\% & 9.8\% \\
 & Decode & \textbf{$<$0.1\%} & 56.1\% & 18.0\% \\
\bottomrule
\end{tabular}

\vspace{2pt}
{\footnotesize\raggedright
$\circ$Aggregate MAPE (\%): $<$0.1/59.0/20.9 for Qwen3-30B-A3B and
$<$0.1/44.9/13.1 for Llama-2-13B (Ours/Charon/KernelSight-LM). $\dagger$Frontier runs on profiling data we
re-collected, because its released A800 set falls short of both its TP$\geq$2 MoE-gating
configuration space and its mixed-batch attention assumptions; $\ddagger$Vidur models this
MoE stack as dense and lacks an A800 configuration, so it is omitted; $\S$Charon runs
its released Roofline engine with its closest template, which lacks an MLA
branch; $\P$KernelSight-LM is our re-implementation of its best-calibrated
shape-aware variant.\par}
\end{table}

\textbf{Graph-level comparison.}
Table~\ref{tab:graph-baseline} breaks per-layer accuracy down by model and
phase: our lookup reaches \textbf{$<$0.1\%} on every profiled row, while both
analytical baselines err in model-dependent directions---Charon concentrates
its error in prefill on the MoE model and in decode on the dense one. Two
mechanisms explain the gap. For Charon, the decode error
tracks the batch-size sensitivity of the measured decode time itself
(7.6$\times$ spread across batch sizes on the A800 MoE profile), and it lacks a KV-cache channel (2.3$\times$
on Llama-2-13B). For KernelSight-LM, the per-kernel efficiency factors fail to hold their
accuracy across shapes ($\eta$ spread of 3.9$\times$ for attention, up to 419$\times$
for launch-bound layernorm kernels). We evaluate both out of the box, without
post-hoc corrections.

\textbf{Analytical and profiled backends.}
 The analytical Roofline backend errs 89.4\% MAPE over 71 profiled A800
samples; the profiled piecewise-linear backend cuts this to 16.3\%.

\subsection{Prediction Accuracy Across the Three Backends}
\label{sec:high-fidelity}

The profiled (piecewise-linear) engine attains 16\% MAPE;
the \textbf{High-Fidelity Predictor} instead reads each kernel
from the profile of the launch the engine replays, cutting operator-level error
to \textbf{$<$0.1\% MAPE} across 252 samples spanning 63 configurations
(56 decode, 7 prefill). It achieves the same accuracy at the end-to-end level
through \emph{dual fusion factors} and \emph{size-dependent fusion scaling},
which absorb the difference between isolated kernel time and a replayed step.
On H100 with Llama-2-13B it
reaches 2.3\% (TTFT), 3.3\% (TBT) and 3.0\% end-to-end (E2E) average error across 7
configurations, 4 of them below 5\% on all three metrics
(recorded in the artifact); the lone
outlier (pf{=}256, 9.1\% TTFT error) reflects thin prefill profiling
coverage.

\begin{table}[t]
\centering
\caption{Capabilities of existing LLM inference simulators.}
\label{tab:simulator-comparison}
\footnotesize
\setlength{\tabcolsep}{2.5pt}
\begin{tabular}{@{}lccccc@{}}
\toprule
\textbf{Capability} & \rotatebox{90}{\textbf{Charon}} & \rotatebox{90}{\textbf{Vidur}} & \rotatebox{90}{\textbf{KernelSight-LM}} & \rotatebox{90}{\textbf{LLMServingSim}} & \rotatebox{90}{\textbf{Ours}} \\
\midrule
Continuous batching       & \texttimes & \checkmark & \checkmark & \checkmark & \checkmark \\
Operator-level sim. & \checkmark & Partial$^*$ & \checkmark & Partial$^\dagger$ & \checkmark \\
Hybrid backend            & \checkmark & \texttimes & \checkmark$^\ddagger$ & \texttimes & \checkmark \\
Disagg.\ serving     & Partial$^\S$ & \texttimes & \texttimes & \texttimes & \checkmark \\
Request sched.        & \texttimes & \checkmark & \checkmark & \checkmark & \checkmark \\
KV\ transfer         & \texttimes & \texttimes & \texttimes$^\P$ & \texttimes & \checkmark \\
MoE\ routing        & \checkmark & \texttimes & \texttimes & \texttimes & \checkmark \\
Speculative\ dec.      & \texttimes & \texttimes & \texttimes & \texttimes & \checkmark \\
TP/PP/EP              & \checkmark & TP/PP & TP/PP & TP/PP & \checkmark$^\circ$ \\
Comm.-compute\ overlap      & \checkmark & \texttimes & Partial$^\|$ & Partial & \checkmark \\
\bottomrule
\end{tabular}
\vspace{2pt}
{\scriptsize\raggedright
$^*$Token/sequence-level random-forest prediction, above the operator level.
$^\dagger$Cycle-accurate but tied to one NPU family.
$^\ddagger$Roofline $\times$ learned per-kernel efficiency; supports
cross-generation prediction~\citep{yao2026kernelsightlm}.
$\S$Static prefill/decode graphs; serving happens offline.
$\P$Prefix caching only.
$\|$Explicit host/CPU channel; all-reduce folded into step time.
$^\circ$Derived from the schedule model rather than from a profile, see
Section~\ref{sec:communication}.\par}
\end{table}

\begin{table}[t]
\centering
\caption{Request timing: TierSim vs vLLM (A800, Qwen3-30B-A3B, TP{=}4, co-located). TTFT and TBT are reported as MAPE against vLLM P50; the raw absolute measurements, including E2E, are in the artifact.}
\label{tab:moe-e2e-validation}
\resizebox{\columnwidth}{!}{%
\begin{tabular}{@{}lrrrr@{}}
\toprule
& \multicolumn{2}{c}{\textbf{TTFT P50 (ms)}} &
  \multicolumn{2}{c}{\textbf{TBT P50 (ms)}} \\
\textbf{Config} & vLLM & Sim (err) & vLLM & Sim (err) \\
\midrule
pf{=}512, qps{=}2  & 117 & 118 (0.4\%) & 40.6 & 40.7 (0.1\%) \\
pf{=}512, qps{=}5  & 116 & 118 (1.2\%) & 40.4 & 40.7 (0.6\%) \\
pf{=}512, qps{=}10 & 117 & 118 (0.7\%) & 40.7 & 40.7 (0.1\%) \\
pf{=}256, qps{=}5  & 117 & 118 (0.1\%) & 40.6 & 40.7 (0.1\%) \\
pf{=}1024, qps{=}5 & 118 & 118 (0.4\%) & 40.7 & 40.7 (0.1\%) \\
\midrule
\textbf{Avg} & & \textbf{0.6\%} & & \textbf{0.2\%} \\
\bottomrule
\end{tabular}}
\end{table}

\paragraph{Graph-level predictor without calibration.}
\label{sec:graph-predictor}

\begin{figure}[t]
\centering
\includegraphics[width=\columnwidth]{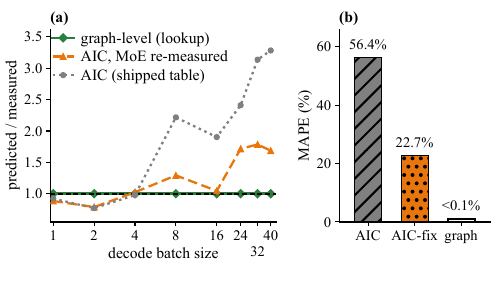}
\caption{Predicted over measured step time against decode batch size, and MAPE
over 1103 decode steps (Qwen3-30B-A3B, A800). The graph-level ratio sits at 1 for the
profiled shapes; the end-to-end agreement is in
Table~\ref{tab:moe-e2e-validation}.}
\label{fig:accuracy}
\end{figure}

The High-Fidelity Predictor reaches 3.0\% MAPE only by calibrating fusion
factors per hardware platform. The \textbf{Graph-Level Predictor}
eliminates that calibration by profiling the \emph{fused CUDA kernel
launches}---the indivisible execution units in production inference systems
like vLLM---directly via forward hooks with CUDA events, at the granularity
the serving framework actually launches. Against profiling measurements of
Llama-2-13B on A800 across 10 configurations (6 prefill, 4 decode) it
reaches \textbf{$<$0.1\% MAPE} on every configuration
(recorded in the artifact), whereas the
analytical Roofline model exhibits 47\% MAPE on the same configurations
because it models individual sub-operations. Composing per-operator costs leaves
that gap open as well: AIConfigurator~\citep{aiconfigurator2025} errs by
56.4\% over 1103 decode steps of the same model, and by 22.7\% once its MoE
rows are re-measured on the same card, while the graph-level table reproduces
the replayed launches it is built from (Figure~\ref{fig:accuracy}).

 Accuracy is reported on the configurations each method was profiled for, as is
standard for this class of simulator. At the end-to-end level the
same predictor stays within 0.6\%/0.2\% of vLLM, against 67\% and 271\% for
Vidur and Frontier (Table~\ref{tab:serving-baseline}).
\textbf{End-to-End Validation on A800.}
 Serving Qwen3-30B-A3B with vLLM v0.18.0 on A800 and profiling the same
hardware, Table~\ref{tab:moe-e2e-validation}
reports the vLLM-measured
metrics for the five workload configurations (150 requests in total, all
successful); at the graph level the predictor again reaches \textbf{$<$0.1\%
MAPE}. The simulated step is the replayed launch, so the graph-level path
runs without the correction factor that the per-kernel and
operator-composition backends carry.

\textbf{Results.} The simulator achieves \textbf{0.6\% average TTFT
error} and \textbf{0.2\% average TBT error}, with both phases within
0.1--1.2\% at every QPS and prefill length.
\textbf{Continuous Batching at Scale.}
 Running the full discrete-event simulator with vLLM's own per-kernel
profile, on the same A800 configuration used in
Table~\ref{tab:moe-e2e-validation} (Qwen3-30B-A3B, TP{=}4, co-located,
$pf{=}512$/$dec{=}128$), reproduces vLLM's decode step time within
\textbf{2.6--3.6\%} at QPS{=}5--10 and end-to-end latency within
\textbf{5.7\%} (recorded in the artifact).

\subsection{Case Studies: Scheduling, MoE Routing, Speculation, and Cache Transfer}
\label{sec:case-summary}

\begin{figure}[t]
\centering
\includegraphics[width=\columnwidth]{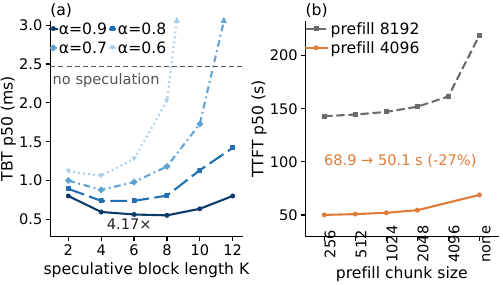}
\caption{Case studies. (a)~TBT P50 against draft length for four acceptance
rates; the dashed line is decode without speculation (2.47\,ms), and triangles
mark series that leave the plotted range. P99 rises sharply beyond $K{=}4$,
which is where the tail optimum sits. (b)~TTFT P50 against chunk size for two
prefill lengths; the rightmost point is the unchunked run.}
\label{fig:cases}
\end{figure}

Per-dimension detail is in the artifact. \textbf{Scheduling:} over the \textbf{48 configurations}
the best-to-worst TTFT spread reaches \textbf{16.9$\times$}. \textbf{Speculative
decoding:} TBT P50 falls from 2.47\,ms to 0.593\,ms at the tail optimum
($K{=}4$, $\alpha{=}0.9$), a \textbf{4.17$\times$} speedup over standard
decode; longer blocks erode the
speedup on a sparse MoE target because verification outsizes drafting
(Figure~\ref{fig:cases}a). \textbf{Chunked prefill:} cutting a 4096-token
prefill into 256-token chunks lowers TTFT P50 from 68.9\,s to 50.1\,s
(\textbf{27\%}), and 8192 tokens from 218.9\,s to 142.9\,s
(\textbf{35\%}) (Figure~\ref{fig:cases}b).

\subsection{Prefill--Decode Disaggregation: A Load-Dependent Investment}

\begin{figure}[t]
\centering
\includegraphics[width=\columnwidth]{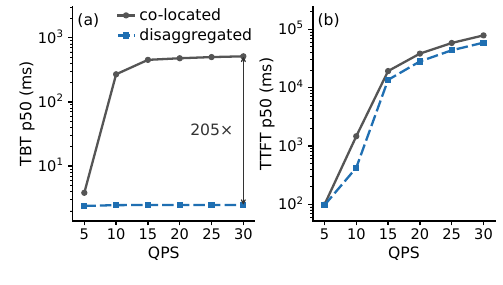}
\caption{TBT and TTFT P50 against offered load, co-located versus
disaggregated (Qwen3-30B-A3B, A800, TP{=}4). Disaggregation holds TBT flat
while the co-located deployment accumulates head-of-line blocking.}
\label{fig:qps-sweep}
\end{figure}

We compare disaggregated deployment (separate prefill and decode clusters)
against co-located deployment (shared GPUs) over
QPS $\in \{5,10,15,20,25,30\}$ (Figure~\ref{fig:qps-sweep}). The two are close
at QPS{=}5, but at QPS{=}30 the co-located TBT P50 reaches 513\,ms against
2.5\,ms, a \textbf{205$\times$} degradation that disaggregation averts. The
cause is head-of-line blocking: prefill batches ($\sim$18\,ms each, queue
depth $\sim$15) delay decode iterations that nominally cost 2.6\,ms,
accumulating over 128 iterations, so disaggregation is a requirement at high
throughput.

\subsection{KV Management under Tiering: Measured on Hardware}
\label{sec:kv-tiering}

\begin{figure}[t]
\centering
\includegraphics[width=\columnwidth]{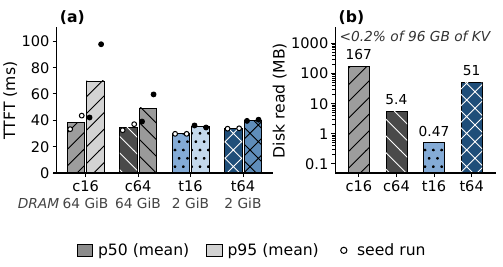}
\caption{Tiered KV management on one A800 (Qwen3-30B-A3B, 1024-token prompts,
128 output tokens, QPS{=}2, 1000 requests per arm, 200 discarded warm-up
requests). \emph{control} reserves a 64\,GiB DRAM tier and \emph{tiered} a
2\,GiB one; the suffix is the number of distinct prompts, so the working set is
1.5\,GB at 16 and 6.1\,GB at 64. Dots are the two seeds; bars are their mean.
(b)~is the whole-run read traffic on the rotational disk, against the roughly
96\,GB of KV the requests touch in all.}
\label{fig:kv-tiers}
\end{figure}

Section~\ref{sec:kv-lifecycle} gives the KV lifecycle its handles, epochs and
primitives and accounts for the traffic a step waits on; what the model leaves open
is which tier justifies its capacity. We
therefore run a three-tier KV stack on a single A800 80\,GB GPU whose slow
tier is a rotational disk (about 485\,MB/s sequential), with one arm per
(DRAM tier, prompt pool) pair and two seeds.
Figure~\ref{fig:kv-tiers} shows the resulting arms, whose working set spans
1.5--6.1\,GB.

\textbf{The fast tier absorbs the reuse.} A 1024-token prompt holds about
96\,MB of KV, so the 1000 requests touch roughly 96\,GB in all. Prefix reuse
holds the prefill work to 17{,}568 tokens with 16 distinct prompts, and to
66{,}672 tokens with 64 distinct prompts. Disk reads over a whole run stay
between 0.1 and 167\,MB, under two thousandths of the KV traffic. All four
arms fall between 29.7 and 43.5\,ms on TTFT P50, and the spread between seeds
(10.2\,ms) exceeds the spread between arms on one seed (3.9\,ms), so the tiers
are indistinguishable at this scale; layering adds overhead below
measurement.

\textbf{The copy dominates, and every arm incurs it.} A request spends
15--37\,ms moving its KV from DRAM to HBM, 15.3--37.5\,s over a run, and the
2\,GiB arms incur about as much of it as the 64\,GiB arms: the overhead is set
by the per-request copy rather than by the capacity of the tier. Offered load
is where the configurations separate. At QPS{=}5 one seed of \emph{tiered-64}
collapses (TTFT P50 434.2\,ms, P95 2592.5\,ms, E2E P50 10.4\,s) while the
other seed of the same arm holds 48.6\,ms, and \emph{control-64} shows the
same instability in milder form (P95 80.7 against 412.8\,ms across the two
seeds); we report the range because the two seeds disagree. The degradation
arrives as a queue rather than as a slower copy.

\textbf{When the cache is lost, the cost manifests elsewhere.} Adding a 32\,GiB
DRAM tier at 3800-token prompts moved TBT by 1.5\% (32.95 to 33.44\,ms) and left
TTFT within noise; 40 distinct contexts instead preempted 26 requests, raised
prefill work by 35.7\% (152{,}000 to 206{,}325 tokens) and moved TTFT from 113
to 2672\,ms while TBT held at 32.66\,ms. KV management costs either a copy
inside the step, which is small, or a re-prefill, which is large.

\subsection{Deployment Takeaways}
\label{sec:takeaways}

\paragraph{Load rather than parallelism sets tail latency at high QPS.}
Offered load moves TTFT by up to 178$\times$ from QPS~5 to QPS~20; a
deployment that tunes TP/PP first and schedules second leaves most of the
improvement on the table.

\paragraph{Disaggregation is a load-dependent investment.}
Below QPS~10 the extra cluster is wasted capacity; above QPS~20 it is what
keeps TBT from collapsing.

\paragraph{Speculation depth must be re-tuned per target model.}
The draft length that is tail-optimal for a dense target mis-fits a sparse MoE target at the same acceptance rate.

\paragraph{A slow KV tier justifies its capacity only when the working set outgrows the fast tier.}
At 1k-token prompts every arm pays the DRAM$\to$HBM copy and the disk tier
stays idle.

\subsection{Approximate Search Against Exhaustive Enumeration}
\label{sec:search-approx}

We compare exhaustive enumeration of every configuration against
coordinate descent over the same space at three offered loads: 5, 10 and 20 QPS.
Descent reaches the same objective value as enumeration at every load,
evaluating about 5\% of the space (27 to 28 points) in under a minute on four
cores, where enumeration needs eight to twenty minutes. Two observations
qualify the result. The winning configuration sets spec~0 at every load,
because TTFT is prefill-bound and speculation buys TBT. The 0.00\% gap is
measured on the 576-point grid rather than bounded: composing the sub-problem
bounds takes an objective that separates across dimensions, and the interaction
terms reported above prevent that.

\begin{table*}[t]
\centering
\caption{Approximate search against exhaustive enumeration, on four cores.
The space holds 576 configurations: 4 scheduling policies $\times$ 2 KV-transfer
modes $\times$ 4 chunk sizes $\times$ 3 speculation depths $\times$ 3 decode
batch sizes $\times$ 2 decode node counts. The objective is the minimum TTFT
P50 among configurations that serve at least 90\% of issued requests; the Gap
column is the relative objective gap against the best enumerated configuration
on that grid. All timings are wall clock on four cores.}
\label{tab:search-approx}
\footnotesize
\setlength{\tabcolsep}{5pt}
\begin{tabular}{@{}lrrrrrl@{}}
\toprule
& \multicolumn{2}{c}{\textbf{Exhaustive enumeration}} & \multicolumn{2}{c}{\textbf{Coordinate descent}} & & \\
\cmidrule(lr){2-3}\cmidrule(lr){4-5}
\textbf{Load} & \textbf{evaluations} & \textbf{wall clock} & \textbf{evaluations} & \textbf{wall clock} & \textbf{Gap} & \textbf{Best configuration} \\
\midrule
5 QPS  & 576 & 477\,s & 27 & 17.1\,s & 0.00\% & fcfs / DIRECT / 256 / spec 0 \\
10 QPS & 576 & 692\,s & 28 & 26.5\,s & 0.00\% & srtf / DIRECT / 256 / spec 0 \\
20 QPS & 576 & 1222\,s & 27 & 46.7\,s & 0.00\% & sjf / PIPELINED / 256 / spec 0 \\
\bottomrule
\end{tabular}
\end{table*}

\subsection{Profiling Cost and the Artifact}
\label{sec:artifact}

A table is a function of four quantities: the engine build, the device, the
parallelism degree and the batch/KV protocol. For the A800 Qwen3-30B-A3B
configuration the table holds 6{,}432 rows: six prefill sizes and
eight decode capture sizes (1, 2, 4, 8, 16, 24, 32, and the 40--128 range).
Every decode point is the median of five replays, and the sidecar
stores the observed spread so a consumer can see whether a table was
collected on a quiet device.

Three events invalidate a table: an engine upgrade that changes kernel
selection, a move to a different accelerator, and a change in tensor
parallelism that reshapes the per-layer kernels. All three are detected at
load time rather than at prediction time---the simulator compares the table's
recorded device, model dimensions and parallelism with the requested
configuration, and falls back to the fused kernel or operator predictor when
they disagree.

The artifact contains the profiling
harness, the tables with their metadata, the request-trace generator, the
simulator, and the scripts that regenerate every table and figure in this paper.

\subsection{Threats to Validity}

\textbf{Internal Validity.} Accuracy depends on profiling quality: A800
attention profiling at pf{=}256 is anomalous, producing the 9.1\% TTFT error
there; we flag such points and interpolate between shapes that have reliable
data.
\textbf{External Validity.} One MoE model on one platform supports the main
evaluation, with end-to-end checks on three others; dense models at scale, MoE
beyond 100B and future accelerators remain untested, and MoE
verification differs fundamentally from dense verification.
\textbf{Construct Validity.} Continuous batching is modeled at iteration
granularity: block placement, eviction order and preemption policy stay outside
the model, and CUDA-graph capture overhead stays outside the model; the RDMA model
misses kernel bypass and CPU offloading; and speculation uses parameterised
acceptance profiles. Operator-level error is measured on the configurations inside each
simulator's profiling coverage; shapes outside it fall back to piecewise
interpolation, for the baselines as well.

\section{Related Work}

\textbf{System simulators.} ASTRA-SIM~\citep{rashidi2020astrasim},
ASTRA-SIM 2.0~\citep{won2023astrasim2}, SimAI~\citep{wang2025simai},
Echo~\citep{feng2024echo} and Lumos~\citep{liang2025lumos} simulate
distributed training parallelism and communication, while a distinct branch of
simulators addresses inference serving
dynamics. The inference simulators differ in
where they draw the line between modeled and measured. Vidur is a
discrete-event simulator that profiles operators on the target hardware and
composes them into layer-level iteration times, with continuous batching,
tensor and pipeline parallelism and replica
placement~\citep{agrawal2024vidur}. LLMCompass models operators
analytically to search accelerator designs and operator-to-hardware
mappings for dense models~\citep{zhang2024llmcompass}. Frontier simulates
stage-structured deployments, including disaggregated prefill-decode and
MoE layers~\citep{feng2026frontier}. Charon unifies training and inference
in one fine-grained framework with a hybrid backend of Roofline, fitted and
learned per-operator models~\citep{yang2026charon}. LLMServingSim
co-simulates hardware and software down to cycles for specific NPU
architectures~\citep{cho2024llmservingsim}, and
KernelSight-LM~\citep{yao2026kernelsightlm} predicts at kernel
granularity. Each simulator estimates the latency of the logical operators or layers that it
composes, whereas TierSim estimates the latency of the fused launches that the
engine's CUDA graph replays. Because one loop drives the scheduler, the KV
transfer and the per-step cost together, batch composition, transfer queueing
and expert skew all affect the latency of the same step.

\textbf{Analytical performance models.} The Roofline
model~\citep{williams2009roofline} bounds an operator by peak throughput
and memory bandwidth; AIConfigurator composes per-operator costs into
multi-framework deployment rankings without
measurement~\citep{aiconfigurator2025}; SimAI combines analytical cost
models with profiled correction terms~\citep{wang2025simai}. They apply to
devices and shapes outside any measured set. What they miss sits beyond the arithmetic: operator fusion
into single launches, replay overhead, and the scheduler state that decides
which shapes a step contains. Section~\ref{sec:evaluation} reports the resulting
error for a Roofline backend (89.4\% MAPE over 71 A800 samples). The simulator
keeps an analytical engine only as the fallback path outside the profile table.

\textbf{Production systems and measurement studies.} Serving practice is
now standard: PagedAttention in
vLLM~\citep{kwon2023efficient}, iteration-level
scheduling~\citep{yu2022orca}, chunked prefill in Sarathi and
Sarathi-Serve~\citep{agrawal2024sarathi,agrawal2024sarathiserve},
split-fusion in DeepSpeed-FastGen~\citep{holmes2024deepspeedfastgen},
disaggregation in DistServe~\citep{zhong2024distserve},
Splitwise~\citep{patel2024splitwise} and
Mooncake~\citep{qin2024mooncake}, plus demand traces from ServeGen and
BurstGPT~\citep{xiang2026servegen}. MoE serving depends on expert
routing under skewed token
distributions~\citep{fedus2022switch,jiang2024mixtral}, while balancing
strategies (expert-parallelism load balancing, EPLB, and variants) and speculative
decoding~\citep{chen2023accelerating,stern2024blockwise,miao2024specinfer,cai2024medusa}
are evaluated on live deployments or at fixed acceptance rates. Two gaps
remain. A measurement is tied to one cluster, one layout and one engine
version, so comparing configurations means re-running the deployment. The
studies themselves focus on dense models and balanced expert load.
The simulator takes their measurements as ground truth, their traces as input,
adds a graph-level model for skewed expert load, and answers configuration
questions before deployment.

\textbf{KV cache lifecycle and tiering.} A KV cache can persist after the GPU
memory that first held it has been reused. LMCache moves blocks between GPU memory, CPU
memory, local storage and the network so that engines and requests can
share them~\citep{liu2025lmcache}, and FlexKV exposes the same four levels
to vLLM and SGLang, with vectored SSD reads and direct-to-GPU
transfer~\citep{flexkv2026}. CachedAttention retains multi-turn KV across
GPU, CPU and SSD and overlaps a layer-wise pre-load with
compute~\citep{gao2024cachedattention}; InfiniGen prefetches only the
tokens the next layer is predicted to need~\citep{lee2024infinigen};
Llumnix migrates a request's cache together with the request, at scheduling
time~\citep{sun2024llumnix}; vAttention decouples the virtual address of a
block from its physical pages, so the two move
independently~\citep{prabhu2024vattention}. Each of these systems decides
where a block lives and when it moves. What they leave out is the cost a step
incurs for the traffic it waits on. The simulators follow the same pattern:
when a step may start, which blocks it waits on, and what a migration
imposes on the step that waits for it all lie outside the modelled time.
One question stays open: when a move keeps the
address of a captured kernel valid---an invariant that our handle and epoch pair
records.

\textbf{Graph execution and capture.} Capture fixes shapes, device
addresses and metadata before replay, so a replayed graph reads the
addresses it recorded~\citep{nvidia2025cudagraph}; PyTorch 2 shows the
software-side form of the same constraint, where an operation that resists
static tracing causes the graph to fall back to eager
execution~\citep{ansel2024pytorch2}. Foundry makes the address binding
explicit: a captured
context carries the device addresses embedded in kernel arguments, so
changing an address invalidates replay itself, independently of the
interconnect topology~\citep{liu2026foundry}. The nearest precedent for relocating data
under a fixed graph is PolyGraph, which keeps one maximal graph and writes
the active shape into GPU memory before replay instead of
re-capturing~\citep{yang2026polygraph}. Capture pins addresses while the data
itself may live elsewhere. TierSim feeds each request's KV readiness time into the
same loop that estimates its decode latency, so a migration delays the step that
waits for it, and the delay is attributed to that step.

\textbf{Automated optimization loops.} A configuration tool scores
candidates with an analytical predictor assembled from a kernel-level
database~\citep{xu2026aiconfigurator}, and agentic kernel search verifies each
candidate on the GPU, where compilation alone costs at least a minute per
kernel and parallel verification is bounded by the GPUs on
hand~\citep{lange2025cudakernel}. The loop that improves the code reports the
same constraint: the wall-clock of one evaluation decides how many generations a
search reaches, whatever a candidate costs to
propose~\citep{novikov2025alphaevolve}. What both leave out is an evaluator that
is exact at the engine's unit and cheap enough to score every candidate in a
sweep, which Section~\ref{sec:design} builds.
\section{Discussion and Limitations}
\label{sec:discussion}

\paragraph{Profiling is a deployment step.}
The graph-level predictor reproduces the measured time at every profiled point
and falls back to a fused-kernel or Roofline estimate in between, so the table
it consults is tied to an engine build, a device and a parallelism degree.
Replay times also drift with device clocks and co-tenancy: in our runs the same
batch varied by a factor of 1.68$\times$ within
4.5 minutes on a shared GPU, a spread larger than most of the modelling errors
reported here.
The tables record the clock state and the simulator reports a range
when the spread is large.

\paragraph{What the model leaves out.}
The lifecycle layer of Section~\ref{sec:kv-lifecycle} accounts for the tier
traffic a step waits on while leaving the schedule unchanged; a recomputed
preempted request is accounted for in the same way. Validation covers
single-node tensor
parallelism and two-node disaggregation; pipeline and multi-node expert
parallelism are modelled through the engine and the transfer models, though
validation stops short of a production cluster.

\section{Conclusion}
\label{sec:conclusion}

We introduced TierSim, a simulator for LLM serving deployments that operates at
two tightly coupled granularities: the execution-level launch events of the
serving engine, and the KV-cache operations that condition these launches. In
TierSim, each cache block is referenced via a versioned handle and migrated
across a hierarchy of memory tiers through a well-defined set of primitives.
These tiers compete for bandwidth, execution is coordinated by hyperedge
barriers, and all operations obey an address-stability invariant---everything
progresses on a unified timeline synchronized with the captured execution graphs
of the serving engine itself. While accurate single-step prediction is a
prerequisite, the true performance outcome of a deployment emerges from the
interplay between evolving KV-cache state and iteration scheduling decisions.
Evaluated on held-out workloads and validated against physical Ampere and Hopper
GPUs, our simulation framework captures the tail performance characteristics of
deployments that isolated per-step estimators fail to account for. Critically,
this evaluation runs on a CPU, enabling deployment decisions to be finalized
before any cluster resources are allocated. We will release the simulator, its
profiling infrastructure, and benchmark suites upon acceptance to facilitate
reproducible pre-deployment planning. By construction, simulation converts
deployment search into an automated optimization loop that can be driven by a
learned model. In the long run, this forms the efficiency component of a
recursive self-improvement (RSI) loop: a model proposes new deployment
configurations for the very serving stack it executes on.

\bibliographystyle{plainnat}
\bibliography{references}

\end{document}